\documentclass[12pt,aps,prl,onecolumn,superscriptaddress,amsmath]{revtex4-2}

\usepackage{setspace}
\usepackage{graphicx}
\usepackage{amsmath}
\usepackage{iftex}
\ifPDFTeX
\usepackage[T1]{fontenc}
\fi
\usepackage{newtxtext}   
\usepackage{newtxmath}   
\usepackage{bm}
\makeatletter\def\frontmatter@affiliationfont{\small\normalfont}\makeatother   
\usepackage{indentfirst}
\usepackage{xcolor}
\usepackage[colorlinks=true, linkcolor=red, citecolor=blue, urlcolor=red]{hyperref}

\newcommand{\todo}[1]{#1} 

\newcommand{\Q}{\mathbf{Q}}
\newcommand{\E}{\mathbf{E}}
\newcommand{\Pv}{\mathbf{P}}
\newcommand{\kv}{\mathbf{k}}
\newcommand{\nv}{\mathbf{n}}
\newcommand{\Si}{\mathbf{S}_i}
\newcommand{\Sj}{\mathbf{S}_j}
\newcommand{\cD}{\mathbf{c}_D}
\newcommand{\Qsq}{\langle Q^2\rangle}
\newcommand{\NiI}{NiI$_2$}

\begin{document}

\setstretch{1.5}

\title{Symmetry-Breaking Polar Phonons for Low-Electric-Field Control of Magnetic Domains in Monolayer NiI$_2$}

\author{Maoqiang Dong}
\affiliation{Key Laboratory of Computational Physical Sciences (Ministry of Education), Institute of Computational Physical Sciences, State Key Laboratory of Surface Physics, and Department of Physics, Fudan University, Shanghai 200433, China}
\affiliation{Hefei National Laboratory, Hefei 230088, China}
\affiliation{State Key Laboratory for Mechanical Behavior of Materials, School of Materials Science and Engineering, Xi'an Jiaotong University, Xi'an, Shaanxi 710049, China}

\author{Haiyan Zhu}
\affiliation{Key Laboratory of Computational Physical Sciences (Ministry of Education), Institute of Computational Physical Sciences, State Key Laboratory of Surface Physics, and Department of Physics, Fudan University, Shanghai 200433, China}
\affiliation{Key Laboratory of Intelligent Optoelectronic Devices and Chips of Jiangsu Higher Education Institutions, School of Physical Science and Technology, Suzhou University of Science and Technology, Suzhou, 215009, China}
\affiliation{Advanced Technology Research Institute of Taihu Photon Center, School of Physical Science and Technology, Suzhou University of Science and Technology, Suzhou, 215009, China}

\author{Hongyu Yu}
\affiliation{Key Laboratory of Computational Physical Sciences (Ministry of Education), Institute of Computational Physical Sciences, State Key Laboratory of Surface Physics, and Department of Physics, Fudan University, Shanghai 200433, China}

\author{Zhi-Xin Guo}
\email{zxguo08@xjtu.edu.cn}
\affiliation{State Key Laboratory for Mechanical Behavior of Materials, School of Materials Science and Engineering, Xi'an Jiaotong University, Xi'an, Shaanxi 710049, China}

\author{Hongjun Xiang}
\email{hxiang@fudan.edu.cn}
\affiliation{Key Laboratory of Computational Physical Sciences (Ministry of Education), Institute of Computational Physical Sciences, State Key Laboratory of Surface Physics, and Department of Physics, Fudan University, Shanghai 200433, China}

\author{Xingao Gong}
\email{xggong@fudan.edu.cn}
\affiliation{Key Laboratory of Computational Physical Sciences (Ministry of Education), Institute of Computational Physical Sciences, State Key Laboratory of Surface Physics, and Department of Physics, Fudan University, Shanghai 200433, China}
\affiliation{Hefei National Laboratory, Hefei 230088, China}

\date{\today}

\begin{abstract}
Picosecond control of magnetic domains with low electric fields is a central goal of spintronics, but an electric field, being even under time reversal, cannot couple linearly to a time-reversal-odd magnetic order parameter. In multiferroics it acts instead through spin-induced polarization, and proposed switching protocols require fields of order 10~MV/cm. Here we propose a different handle: a symmetry-breaking polar phonon, that is, an infrared-active mode whose anisotropic squared displacement transforms like the domain order parameter. Under resonant, linearly polarized driving, the displacement reverses every half cycle, but its square does not. Through the bond-direction dependence of exchange, this cycle-averaged square breaks the symmetry relating the domains, without requiring spin-induced polarization. To test this mechanism, we develop an equivariant machine-learning potential that jointly predicts spin-lattice energies and spin-dependent Born effective charges. In monolayer \NiI{}, our simulations predict that driving the 4.19-THz phonon lowers the 40-ps selection threshold from 6--8~MV/cm for static fields to 0.3--0.4~MV/cm. The reduction stems from the resonant gain in the mean-square displacement, which at exact resonance reaches $(\omega_0/\gamma)^2/2$ relative to an equal static field, with $\omega_0$ the phonon frequency and $\gamma$ the damping rate. As the resulting bias follows the vibration axis, a field along one of the stripe axes selects the domain whose stripes lie parallel to it. Spatially patterned fields therefore write domain walls at chosen positions; these walls carry bound charge and topological spin textures and could serve as field-written channels for electronic transport. We further derive a symmetry criterion for suitable modes, which in-plane polar doublets meet in crystal with a threefold or higher principal rotation axis. The mechanism should therefore extend beyond multiferroics to orientational domains in a broad class of magnetic insulators.
\end{abstract}

\maketitle

\begin{figure*}[t!]
\centering
\includegraphics[width=\textwidth]{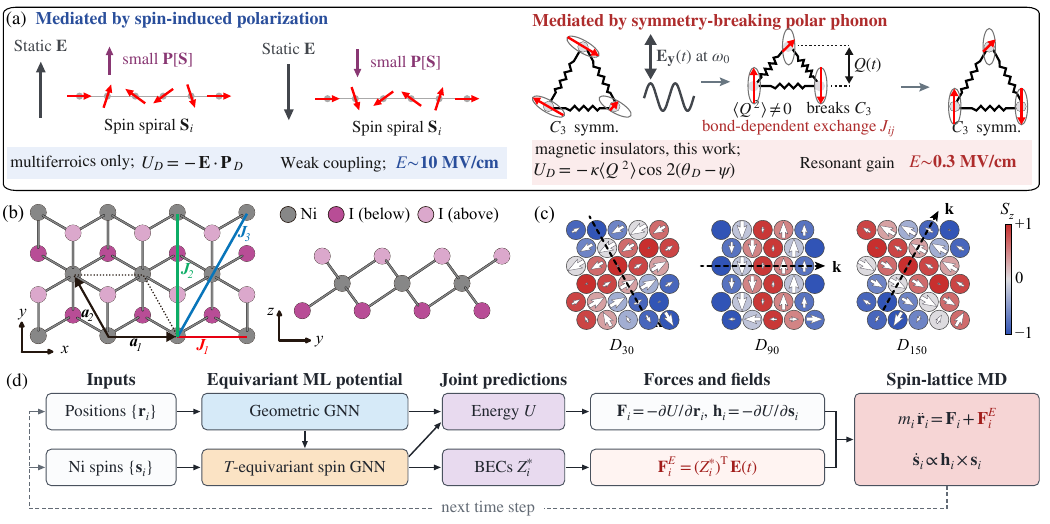}
\caption{\label{fig:model}Two routes for electric-field control of magnetic domains, and the structure, spiral domains, and ML-multiferroic potential of monolayer \NiI{}. (a) In the conventional polarization-mediated route (left), the field couples to the domain dipole $\Pv_D$ induced by noncollinear spins, giving $U_D=-\E\cdot\Pv_D$. In the symmetry-breaking polar-phonon route proposed here (right), resonant driving at $\omega_0$ excites a polar mode $Q(t)$. For a linearly driven mode of suitable symmetry, the anisotropic second moment of the displacement breaks $C_3$ and modulates exchange $J_{ij}$ according to bond direction. The thick bond parallels the vibration axis. For stripes at angle $\theta_D$ and a vibration axis at $\psi$, the quadratic bias is $U_D=-\kappa\Qsq\cos2(\theta_D-\psi)$ [Eq.~\eqref{eq:UD}]. This route requires no polarization of magnetic origin. Field values are illustrative; in the simulations of Fig.~\ref{fig:static}, both static and resonant fields act on the ions through spin-dependent Born effective charges. (b) Top and side views identify lattice vectors $\mathbf{a}_1$ and $\mathbf{a}_2$ and first- through third-neighbor exchange paths. Gray denotes Ni and dark (light) purple denotes I below (above) the Ni plane. (c) Arrows and color in each $5\times5$ Ni patch give the in-plane spin components and $S_z$, respectively. Stripes at $30^\circ$, $90^\circ$, and $150^\circ$ to $x$ run perpendicular to $\kv$. (d) Energy derivatives give forces and effective magnetic fields, and Born effective charges couple the applied field to the ions.}
\end{figure*}

Rapid control of magnetic domains with low electric fields is a central goal of low-power spintronics. Domain orientation governs anisotropic transport and spin-wave propagation~\cite{ElectericFieldSwitchDomain,liu2019current,PhysRevLett.88.157201}. Individually addressable domain walls can contribute to resistance, bind charge, and host topological spin textures~\cite{Catalan2012,Meier2022,4hzc-bm2f,Maranzana2026}. Selecting one orientation requires lifting the degeneracy imposed by crystal symmetry. Yet an electric field, being even under time reversal, cannot couple linearly to a time-reversal-odd magnetic order parameter and must act through a time-reversal-even intermediary. In type-II multiferroics, this intermediary is the polarization induced by noncollinear spins [left panel of Fig.~\ref{fig:model}(a)]~\cite{type2mulfer,type2mulfer2,spaldin2019advances}. Because this polarization arises from spin-orbit coupling, it is typically weak, so the resulting energy bias between domains is small at low fields.

Monolayer \NiI{} is a representative example of this challenge [Fig.~\ref{fig:model}(b)]~\cite{Song2022,pan2026long,amini2024atomic,fumega2022microscopic}. Threefold rotation ($C_3$) relates three degenerate spiral domains with distinct propagation vectors $\kv$ [Fig.~\ref{fig:model}(c)]~\cite{PhysRevLett.131.036701}. The direction of $\kv$ sets the axes of the spin-induced in-plane polarization and the odd-parity spin splitting~\cite{Song2025}. Quasistatic fields can move existing walls, but mobility and pinning constrain their motion~\cite{type2mulfer2,Song2025,Maranzana2026}. In other multiferroics, proposed picosecond chirality switching uses fields of order 10~MV/cm, either static~\cite{Bhattacharjee2014} or resonant with an electromagnon~\cite{Mochizuki2010}. Experiments on electromagnon excitation have so far observed only transient spin-plane rotation~\cite{Kubacka2014}. Hence, rapid selection of a single spiral orientation at low field remains an open challenge.

Here we propose to select magnetic domains by breaking the symmetry between them with a resonantly driven, symmetry-breaking polar phonon, that is, an infrared-active mode whose anisotropic squared displacement transforms like the domain order parameter [right panel of Fig.~\ref{fig:model}(a)]. An infrared-active mode carries a large lattice dipole, so even a weak linearly polarized field drives it along a fixed axis, and resonance amplifies the displacement by the quality factor of the mode~\cite{Forst2011,Nova2017,Disa2020,Afanasiev2021,Stupakiewicz2021}. The displacement reverses every half cycle, but its quadratic modulation of exchange produces a time-reversal-even uniaxial bias that distinguishes bond directions and breaks $C_3$ in \NiI{}. Nothing in this argument relies on polarization of magnetic origin, so the mechanism should operate in magnetic insulators whose polar modes couple to exchange in the required symmetry channel. Testing this mechanism, however, requires following the coupled dynamics of spins and ions in an electric field. Model Hamiltonians prescribe the exchange-displacement relation~\cite{Bhattacharjee2014,Mochizuki2010,Strungaru2024}, and most neural-network potentials describe either magnetic interactions~\cite{PhysRevB.109.144426,PhysRevB.110.104427} or the response to electric fields~\cite{yu2025prediction,Falletta2025}. A concurrent preprint couples the two by learning a spin-dependent total dipole~\cite{Cheng2026}. Resonant excitation of a polar mode is instead governed by the field-induced force on each ion. We therefore develop an equivariant machine-learning (ML) potential for multiferroics that learns spin-dependent Born effective charges (BECs) directly, together with spin-lattice energies [Fig.~\ref{fig:model}(d)]. This ML-multiferroic potential is trained on noncollinear density-functional theory (DFT) with spin-orbit coupling. We test the mechanism in \NiI{}, where spin-induced polarization also provides a conventional route to domain control. In spin-lattice molecular dynamics (MD) simulations~\cite{tranchida2018massively}, we drive the zone-center $E_u$ phonon at 4.19~THz. The predicted 40-ps selection threshold falls roughly twentyfold, from 6--8~MV/cm under static fields to 0.3--0.4~MV/cm. Patterned fields also write domain walls carrying bound charge and topological spin textures.

The potential combines SpinGNN~\cite{PhysRevB.109.144426,PhysRevB.110.104427} and the equivariant BEC model DREAM~\cite{yu2025prediction} within NequIP/Allegro~\cite{batzner20223,musaelian2023learning,geiger2022e3nn}. Section~S1, Fig.~S1, and Table~S1 of the Supplemental Material (SM)~\cite{supp} detail the network and training. The BEC $Z^*_{i,\alpha\beta}$ gives the change in dipole component $\alpha$ per unit displacement of ion $i$ along $\beta$. Both static and sinusoidal fields enter through the ionic force $F_{i,\beta}=\sum_\alpha Z^*_{i,\alpha\beta}E_\alpha$. Through the spin dependence of the BECs and the spin-lattice coupling, this force also captures the ionic part of the magnetoelectric response. The electronic contribution to the spin-induced polarization is not included in either protocol. The potential reproduces DFT energies, forces, transverse effective fields, and BECs across 327 validation and test configurations (Fig.~S2 of SM~\cite{supp}). The MD phonon and magnon spectra follow the DFT phonon and model spin-wave dispersions, respectively (Sec.~S2 and Fig.~S3 of SM~\cite{supp}).

For the spiral order in monolayer \NiI{}~\cite{PhysRevLett.131.036701}, our potential predicts a proper-screw ground state with spin-plane normal $\nv$ parallel to $\kv$. For propagation along $x$, our calculated \(\kv\approx(0.22,-0.11,0)\) in reciprocal-lattice units gives a spiral wavelength of 17.9~\AA{}, consistent with the propagation vector and wavelength 17.6~\AA{} reported in Ref.~\cite{pnas_jiwei}. Stripes of constant spiral phase run perpendicular to $\kv$. Their angle $\theta_D$ from $x$ labels the domains $D_{30}$, $D_{90}$, and $D_{150}$ [Fig.~\ref{fig:model}(c)]. To track selection, we measure the fraction $\eta_D$ of all Ni sites assigned to domain $D$. The largest local spiral amplitude determines the assignment unless all amplitudes fall below the cutoff (Sec.~S3B and Eqs.~(S2) and (S3) of SM~\cite{supp}). Independent zero-field runs end in multidomain states and collectively sample all three orientations (Sec.~S3C and Fig.~S4 of SM~\cite{supp}).

\begin{figure*}[t!]
\centering
\includegraphics[width=\textwidth]{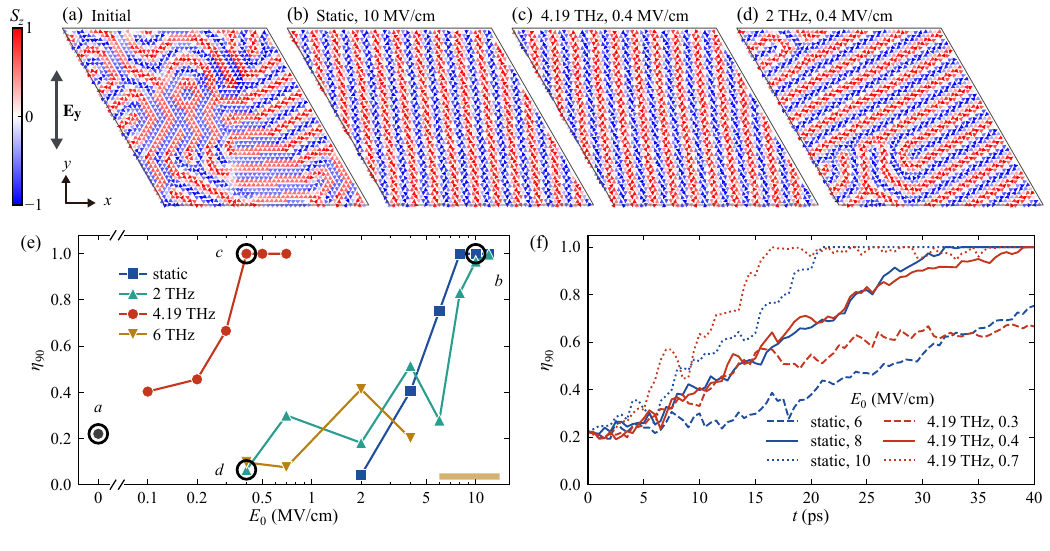}
\caption{\label{fig:static}Domain selection by fields along $y$. (a) The spin map gives the common initial state. (b) A static field of 10~MV/cm selects vertical stripes. (c),(d) Sinusoidal fields of 0.4~MV/cm drive the system at 4.19 and 2~THz, respectively. Arrows give in-plane spins and color gives $S_z$. Maps (b)--(d) include 10~ps of field-free relaxation at 1~K after 40~ps of driving. (e) The $D_{90}$ fraction at 40~ps is plotted against static strength or peak amplitude $E_0$. The zero-field point marks the initial fraction. Circles link the initial state and the drive conditions to (a)--(d), and the bar marks the loss of spiral order at 6~THz. (f) The traces give the domain fraction near the static and 4.19-THz thresholds.}
\end{figure*}

For both static and sinusoidal fields (Sec.~S3A of SM~\cite{supp}), we define successful selection as a target-domain fraction $\eta_{90}\ge0.95$ at the end of the 40-ps drive; the reported threshold intervals bracket the highest sampled field below and the lowest sampled field meeting this criterion. We start from the same zero-field multidomain state in a periodic $45\times45$ cell ($\eta_{90}=0.22$) and apply the field along $y$ [Fig.~\ref{fig:static}(a)]. At a static field of 6~MV/cm, $D_{90}$ covers only 75\% of the sites after 40~ps. At 8~MV/cm it fills the cell within 32~ps [Fig.~\ref{fig:static}(e),(f)]. The selected stripes run parallel to the field [Fig.~\ref{fig:static}(b), Sec.~S4 and Fig.~S5 of SM~\cite{supp}]. This bracket refers to selection within 40~ps; quasistatic fields act instead through slower, pinning-limited wall motion. The field scale is comparable to that predicted for picosecond chirality switching in other multiferroics~\cite{Bhattacharjee2014,Mochizuki2010}. In the selected state the time-averaged local spin-induced dipole component $p_y$ is nearly uniform and reverses with the static field (Fig.~S6 of SM~\cite{supp}).

\begin{figure}[htbp]
\centering
\includegraphics[width=0.5\columnwidth]{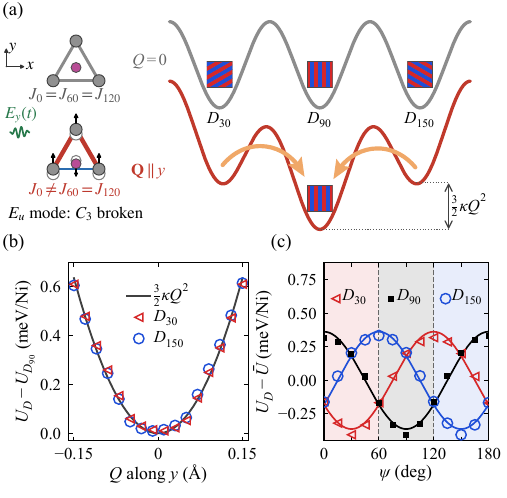}
\caption{\label{fig:mech}Spiral-domain energies under a polar displacement. (a) The three domains in Fig.~\ref{fig:model}(c) are degenerate at $Q=0$ (gray). Displacement along $y$ (red) favors $D_{90}$ over $D_{30}$ and $D_{150}$. At left, the three bond directions of a Ni$_3$ plaquette are equivalent at $Q=0$. The $E_u$ displacement along $y$ (arrows) makes the $0^\circ$ bond inequivalent, breaking $C_3$. Open circles mark the equilibrium positions of Ni and I. Displacements are exaggerated for clarity. (b) Symbols give frozen-phonon energies of $D_{30}$ and $D_{150}$ relative to $D_{90}$ for signed Ni displacements along $y$. The joint fit to the even part gives $(3/2)\kappa Q^2$ with $\kappa=18.8$~meV\,\AA$^{-2}$ per Ni. (c) Symbols give energies $U_D-\bar U$ (meV/Ni) relative to the three-domain mean $\bar U$ versus displacement angle $\psi$ (degrees) at $|\Q|=0.15$~\AA. Curves give separate second-harmonic fits and shading marks the lowest-energy domain.}
\end{figure}

We next turn to the zone-center $E_u$ doublet, in which Ni and I move in opposite directions [Fig.~\ref{fig:mech}(a)]. The doublet couples linearly to an in-plane field. For the in-plane Ni displacement $\Q=(Q_x,Q_y)$, the cycle-averaged $E_g$ component of the symmetric square is $(\langle Q_x^2-Q_y^2\rangle,2\langle Q_xQ_y\rangle)$. The pair transforms like the stripe director and retains the field axis even when the mean displacement vanishes (Sec.~S5A and Table~S2 of SM~\cite{supp}). The $E_u$ doublet is therefore a symmetry-breaking polar phonon in the sense defined above.

We apply a sinusoidal field along $y$ with peak amplitude $E_0$ at the DFT frequency of 4.19~THz. At 0.3~MV/cm, $\eta_{90}=0.67$ at the end of the drive and selection remains incomplete after field removal. At 0.4~MV/cm, $D_{90}$ fills the cell about as fast as under a static field of 8~MV/cm [Fig.~\ref{fig:static}(c),(e),(f)]. The resonant threshold of 0.3--0.4~MV/cm is thus about one twentieth of the static threshold. At 2 and 6~THz, multiple domains persist at 0.4~MV/cm [Fig.~\ref{fig:static}(d),(e)]. At 2~THz, selection requires 8--10~MV/cm. At 6~THz, fields up to 4~MV/cm fail to select a domain, and at stronger fields spiral order is lost during the drive (Sec.~S5B and Fig.~S7 of SM~\cite{supp}).

The preferred orientation depends on the axis of linear polarization. For a 4.19-THz drive at 0.7~MV/cm, we vary the angle $\varphi_E$ from $x$ between runs. At $\varphi_E=30^\circ$, $90^\circ$, or $150^\circ$, the domain with stripes parallel to the field fills the cell. At $0^\circ$, $60^\circ$, or $120^\circ$, the field bisects two stripe axes and favors them equally by symmetry. The third domain disappears, but the populations of the two favored orientations can vary between runs (Sec.~S5C and Fig.~S8 of SM~\cite{supp}). This angular dependence is consistent with a quadratic bias that preserves the stripe preference under field reversal. The spin-induced dipole also behaves differently from the static case (Fig.~S6 of SM~\cite{supp}): at 0.7~MV/cm and 4.19~THz, the local $p_y$ in $D_{90}$ averaged over the final 5~ps of driving is strongly suppressed, with only localized residual variation. Resonant selection thus proceeds without a sizable time-averaged spin-induced polarization along the field.

To identify the origin of the quadratic bias, we fit a spin Hamiltonian $H_s(\Q)$ for \NiI{}~\cite{PhysRevLett.131.036701} to frozen-phonon energies from the ML-multiferroic potential. The in-plane Ni displacement $\Q=Q(\cos\psi,\sin\psi)$ specifies the $E_u$ distortion, with $Q$ the amplitude and $\psi$ the angle from $x$. Here $\Si$ and $\Sj$ denote unit spins on Ni sites $i$ and $j$. Each bond enters once (Fig.~\ref{fig:model}(b) and Fig.~S9 of SM~\cite{supp}). The Hamiltonian reads
\begin{widetext}
\begin{equation}
H_s(\Q)=\sum_{\langle i,j\rangle}\Bigl[J_{ij}\,\Si\cdot\Sj+B_{ij}(\Si\cdot\Sj)^2+K_{ij}(\Si\cdot\bm{\gamma}_{ij})(\Sj\cdot\bm{\gamma}_{ij})+\mathbf{D}_{ij}\cdot(\Si\times\Sj)\Bigr]+A_{zz}\sum_i(S_i^z)^2 .
\label{eq:H}
\end{equation}
\end{widetext}
Isotropic exchange $J_{ij}$ extends to third neighbors. First neighbors also carry biquadratic exchange $B_{ij}$, Kitaev exchange $K_{ij}$, and the Dzyaloshinskii-Moriya (DM) interaction $\mathbf D_{ij}$. The Kitaev axis $\bm{\gamma}_{ij}$ is the unit normal to the Ni$_2$I$_2$ plaquette. The coefficient $A_{zz}$ describes single-ion anisotropy (Sec.~S6A of SM~\cite{supp}).

Inversion about the undistorted bond midpoint interchanges $i$ and $j$ and reverses $\Q$. Hence the symmetric couplings $X\in\{J,B,K\}$ are even in $\Q$. For a bond $\mathbf r_{ij}=\mathbf r_j-\mathbf r_i$ at angle $\chi_{ij}$ to $x$, the leading fitted correction is $X_{ij}-X=[\alpha_X+\beta_X\cos2(\chi_{ij}-\psi)]Q^2$. The isotropic term shifts equivalent bonds equally, whereas the bond-nematic term proportional to $\beta_X$ distinguishes bond orientations. The DM vector is odd in $\Q$. Its leading fitted term is $\mathbf D_{ij}\simeq\zeta Q\sin(\psi-\chi_{ij})\hat{\mathbf z}$ along the layer normal, with $\zeta=2.23$~meV\,\AA$^{-1}$ (Eq.~(S4) of SM~\cite{supp}).

In a single-$\kv$ spiral, spins on bond $ij$ differ in phase by $\kv\cdot\mathbf r_{ij}$. The harmonic lattice energy is common to all domains and cancels from their energy differences. Summing Eq.~\eqref{eq:H} over bond axes gives the leading domain-dependent energy per Ni (Sec.~S6B of SM~\cite{supp}),
\begin{equation}
\begin{aligned}
U_D(\Q)&=\cD\cdot\Q-\kappa Q^2\cos 2(\theta_D-\psi),\\
\cD&=g\,\zeta\,n_z\,(\hat{\mathbf z}\times\hat{\kv}).
\end{aligned}
\label{eq:UD}
\end{equation}
The coefficient $\kappa$ combines the bond-nematic contributions from different shells (Eq.~(S7) of SM~\cite{supp}). The linear DM coefficient $\cD$ depends on the out-of-plane component $n_z=\nv\cdot\hat{\mathbf z}$ of the spin-plane normal. Here $\hat{\kv}$ is the unit propagation vector and $g=1.63$ comes from the first-neighbor sum. For a proper screw, $\nv\parallel\kv$ lies in plane, so $n_z=0$ and the linear term vanishes. Positive $\kappa$ favors stripes parallel to the displacement for either sign of $\Q$. A static field can activate the linear term by tilting the spin plane.

We test Eq.~\eqref{eq:UD} by freezing the $E_u$ mode with each spiral fixed in its proper-screw configuration. For $\Q\parallel y$, the predicted energies of $D_{30}$ and $D_{150}$ exceed that of $D_{90}$ by $(3/2)\kappa Q^2$. The splittings follow a quadratic trend and reach 0.61~meV per Ni at $Q=0.15$~\AA{} [Fig.~\ref{fig:mech}(b)]. At this amplitude the energies follow $-\cos 2(\theta_D-\psi)$, with minima along the respective stripe axes spaced $60^\circ$ apart [Fig.~\ref{fig:mech}(c)]. Fitting the sign-averaged splittings gives $\kappa=18.8$~meV\,\AA$^{-2}$ per Ni (Sec.~S6D, Fig.~S10, and Eq.~(S12) of SM~\cite{supp}). Inserting the fitted $\beta_X$ into Eq.~(S7) of SM~\cite{supp} gives $\kappa=13.8$~meV\,\AA$^{-2}$ per Ni. The spin Hamiltonian thus recovers about 73\% of the full-potential coefficient, with the largest contributions from the modulation of $J_1$ and $J_3$; the remainder is not captured by the fitted model. We use the full-potential coefficient below.

Resonance lowers the threshold roughly twentyfold (Fig.~\ref{fig:static}) because it amplifies the mean-square displacement that enters the quadratic term of Eq.~\eqref{eq:UD}. For harmonic motion along $y$ and a fixed spin plane, the linear term in Eq.~\eqref{eq:UD} averages to zero. The inclined domains then lie $(3/2)\kappa\Qsq$ above $D_{90}$ on average. We model the $E_u$ mode as a damped oscillator with natural angular frequency $\omega_0$ and total damping rate $\gamma$ (Sec.~S7A of SM~\cite{supp}). A static field $E_0$ produces displacement $Q_s$. For sinusoidal driving at angular frequency $\omega$ with the same peak field, the steady-state gain is
\begin{equation}
G\equiv\frac{\Qsq_{\mathrm{ac}}}{Q_s^2}
=\frac{\omega_0^4}{2[(\omega_0^2-\omega^2)^2+\gamma^2\omega^2]}.
\label{eq:Q2}
\end{equation}

At exact resonance, $\omega=\omega_0$, the gain reduces to $G=(\omega_0/\gamma)^2/2$, so it is set by the ratio of the phonon frequency to the damping rate.
To determine the intrinsic damping, we excite the $y$-polarized mode by a velocity impulse in a single-domain $D_{90}$ cell equilibrated at 10~K. We fit a damped cosine to the signed Ni displacement $q(t)$ during free decay in microcanonical MD. The fit gives $\omega_0/2\pi=4.134$~THz and $\gamma_{\rm intr}/2\pi=0.023$~THz. Adding the lattice bath rate $\gamma_{\rm bath}/2\pi=0.050$~THz gives $\gamma/2\pi=0.073$~THz (Sec.~S7B and Fig.~S11 of SM~\cite{supp}). The 4.19-THz drive is thus slightly detuned. Equation~\eqref{eq:Q2} gives $G\approx470$ at the drive frequency, compared with 533 from the MD amplitude and static response slope (Sec.~S7C of SM~\cite{supp}). The MD gain implies a $\sqrt{533}\approx23$-fold field reduction at fixed $\Qsq$, consistent with the roughly twentyfold reduction in the selection threshold [Fig.~\ref{fig:static}(e)]. At 2~THz, $G\approx0.85$ is consistent with a threshold slightly above the static value.

When damping dominates detuning, Eq.~\eqref{eq:Q2} predicts that the field required for fixed $\Qsq$ grows approximately linearly with total damping. A separate scan at 1~K, in a larger cell, confirms this trend: the threshold grows approximately linearly with bath damping for $\gamma_{\rm bath}/(2\pi)\geq0.15$~THz and reaches about 1~MV/cm at $\gamma_{\rm bath}/(2\pi)=0.3$~THz (Sec.~S7D and Fig.~S12 of SM~\cite{supp}).

Returning to the 10-K simulations, we compare the estimated domain splittings at the upper ends of the static and 4.19-THz threshold intervals. At 0.4~MV/cm, the drive yields $\Qsq=2.1\times10^{-3}$~\AA$^2$, giving a quadratic splitting of 0.06~meV per Ni with the full-potential coefficient. At 8~MV/cm, the estimated static quadratic splitting is about 0.045~meV per Ni. The static field also tilts the spin plane ($|n_z|=0.50$ for $D_{90}$). Assuming equal tilt magnitudes across domains, we estimate a linear DM contribution of 0.035~meV per Ni. The total static splitting is then about 0.08~meV per Ni (Sec.~S6C of SM~\cite{supp}). Thus a resonant field one twentieth as strong produces a quadratic bias comparable to the combined exchange and DM bias estimated at the static threshold.

\begin{figure*}[t!]
	\centering
	\includegraphics[width=\textwidth]{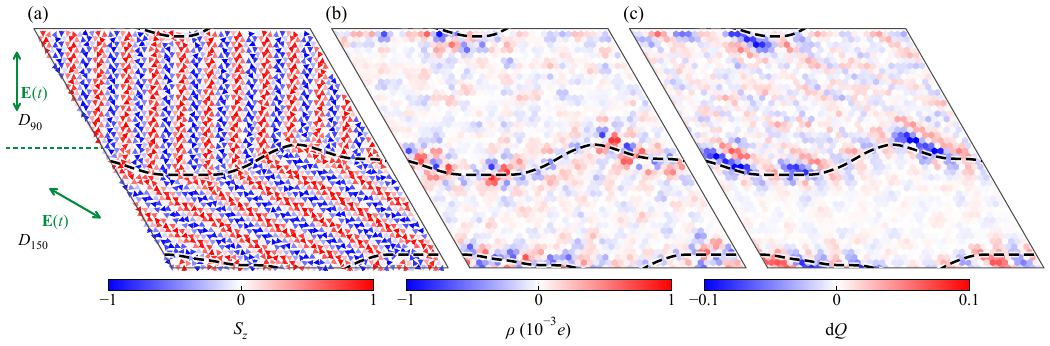}
	\caption{\label{fig:split}Domain walls written by a split field (4.19~THz, 0.7~MV/cm, 40~ps at 10~K, then 10~ps without the field at 1~K). (a) Green arrows mark field axes at $90^\circ$ above and $150^\circ$ below the green dashed line, favoring $D_{90}$ and $D_{150}$, respectively. Spin arrows give in-plane components and color gives $S_z$. Black dashed curves trace walls throughout. (b) The generalized spin-current model~\cite{PhysRevLett.107.157202,pan2026long} gives the site dipoles $\mathbf p_i$. Their negative discrete divergence gives the bound charge $\rho_i$ in units of $10^{-3}e$ per Ni. Strips around the central and periodic walls carry $+0.015e$ and $-0.010e$, respectively. (c) The local topological charge $\mathrm{d}Q$ sums to $Q_{\rm top}=-3$ over the periodic cell.}
\end{figure*}

We exploit the local stripe preference to write neighboring domains with a patterned resonant field. At 4.19~THz and 0.7~MV/cm, we impose a field along $y$ in the upper half and at $150^\circ$ in the lower half. After driving and field-free relaxation, $D_{90}$ accounts for 99\% of assigned sites above the boundary and $D_{150}$ for 81\% below. The walls lie within 2~nm of the imposed boundaries. They carry opposite bound charges and concentrate topological charge (Fig.~\ref{fig:split} and Secs.~S8A through S8C of SM~\cite{supp}). Section~S8D, Fig.~S13, and Table~S3 of SM~\cite{supp} give populations for other field orientations. Experimental tests would use multicycle terahertz fields, and patterned writing could exploit near-field structures that set the local field axis.

Topological spin textures and signatures of bound charge have been observed at domain walls in monolayer \NiI{}~\cite{4hzc-bm2f}. Bound charge can modify wall conductance, and topological textures can produce a Hall response~\cite{Catalan2012,Meier2022,Neubauer2009,Nagaosa2013,Fert2017}. Field-written walls could therefore serve as transport channels or support multiple resistance states.

Before closing, we emphasize that the multiferroicity of \NiI{} plays no essential role in the domain selection; it only endows the written walls with bound charge. The selection obeys a general symmetry criterion: an infrared-active mode must have a symmetric square containing the representation that distinguishes the domains (here $E_g\subset[E_u\otimes E_u]_{\rm s}$) and must modulate exchange in that channel (Sec.~S9 and Table~S4 of SM~\cite{supp}). In crystals with a threefold or higher principal rotation axis, an in-plane polar doublet automatically meets  the representation requirement for domains distinguished by an in-plane director. Such domains include propagation-vector domains in spiral magnets and zigzag domains in honeycomb antiferromagnets~\cite{Johnson2015RuCl3,Wildes2015NiPS3,Zhang2021FePS3}. Because $\Qsq$ is even under time reversal and, in centrosymmetric crystals, under inversion, it targets orientational rather than time-reversed or inversion-related domains. The low field follows from two features of the mechanism: the sustained resonant drive accumulates the displacement over many cycles, enhancing $\Qsq$ by $(\omega_0/\gamma)^2/2$ at exact resonance, and the zero-field degeneracy of the domains allows even a weak exchange anisotropy to favor one orientation.

In summary, we have shown that a symmetry-breaking polar phonon provides an efficient electrical handle on magnetic domains. In monolayer \NiI{}, resonant driving lowers the 40-ps selection threshold from 6--8 to 0.3--0.4~MV/cm by amplifying the mean-square displacement that modulates exchange according to bond direction, and patterned fields write walls carrying bound charge and topological spin textures. Because the mechanism rests on symmetry rather than on magnetically induced polarization, it offers a general route to electrical control of orientational domains in magnetic insulators, and the ML-multiferroic potential provides a means of identifying suitable modes and materials.

\begin{acknowledgments}
\todo{We are grateful for valuable discussions
	with Prof. Tong Zhang. The Basic Science Center Program of the National Natural Science Foundation of China supported this work (Grant No. 12188101). We also received support from the Ministry of Science and Technology of the People's Republic of China (Grants No. 2022YFA1402901 and No. 2024YFA1408501). The National Natural Science Foundation of China provided support under Grant No. 12474237. Additional support came from the Science Fund for Distinguished Young Scholars of Shaanxi Province (Grant No. 2024JC-JCQN-09). The Youth Science Fund of the National Natural Science Foundation of China also supported this work (Grant No. 12604361).}
\end{acknowledgments}

\nocite{PhysRevB.54.11169,PhysRevB.47.558,PhysRevB.88.094407,togo2015first,toth2015linear,thompson2022lammps,Berg1981}
\hypersetup{urlcolor=blue}
\bibliography{NiI2}

@article{ElectericFieldSwitchDomain,
  url = {https://doi.org/10.1039/d3mh00378g},
    author = {Chen, Aitian and Piao, Hong-Guang and Zhang, Chenhui and Ma, Xiao-Ping and Algaidi, Hanin and Ma, Yinchang and Li, Yan and Zheng, Dongxing and Qiu, Ziqiang and Zhang, Xi-Xiang},
    title = { {Switching magnetic strip orientation using electric fields} },
    journal = {Materials Horizons},
    volume = {10},
    number = {8},
    pages = {3034-3043},
    year = {2023},
    month = {08},
    issn = {2051-6347}
}

@article{liu2019current,
  url = {https://doi.org/10.1038/s41565-019-0429-7},
  title={ {Current-controlled propagation of spin waves in antiparallel, coupled domains} },
  author={Liu, Chuanpu and Wu, Shizhe and Zhang, Jianyu and Chen, Jilei and Ding, Jinjun and Ma, Ji and Zhang, Yuelin and Sun, Yuanwei and Tu, Sa and Wang, Hanchen and Liu, Pengfei and Li, Chexin and Jiang, Yong and Gao, Peng and Yu, Dapeng and Xiao, Jiang and Duine, Rembert and Wu, Mingzhong and Nan, Ce-Wen and Zhang, Jinxing and Yu, Haiming},
  journal={Nature Nanotechnology},
  volume={14},
  number={7},
  pages={691--697},
  year={2019},
  publisher={Nature Publishing Group UK London}
}

@article{PhysRevLett.88.157201,
  url = {https://doi.org/10.1103/PhysRevLett.88.157201},
  title = { {Individual Domain Wall Resistance in Submicron Ferromagnetic Structures} },
  author = {Danneau, R. and Warin, P. and Attan{\'e}, J. P. and Petej, I. and Beign{\'e}, C. and Fermon, C. and Klein, O. and Marty, A. and Ott, F. and Samson, Y. and Viret, M.},
  journal = {Physical Review Letters},
  volume = {88},
  issue = {15},
  pages = {157201},
  numpages = {4},
  year = {2002},
  month = {Mar},
  publisher = {American Physical Society}
}

@article{
type2mulfer,
  url = {https://doi.org/10.1126/science.aaz4312},
author = {Ryoji Masuda  and Yoshio Kaneko  and Yoshinori Tokura  and Youtarou Takahashi },
title = { {Electric field control of natural optical activity in a multiferroic helimagnet} },
journal = {Science},
volume = {372},
number = {6541},
pages = {496-500},
year = {2021}
}

@article{
type2mulfer2,
  url = {https://doi.org/10.1126/science.1260561}, 
author = {Masakazu Matsubara  and Sebastian Manz  and Masahito Mochizuki  and Teresa Kubacka  and Ayato Iyama  and Nadir Aliouane  and Tsuyoshi Kimura  and Steven L. Johnson  and Dennis Meier  and Manfred Fiebig },
title = { {Magnetoelectric domain control in multiferroic {TbMnO}$_3$} },
journal = {Science},
volume = {348},
number = {6239},
pages = {1112-1115},
year = {2015}
}

@article{spaldin2019advances,
  url = {https://doi.org/10.1038/s41563-018-0275-2},
  title={ {Advances in magnetoelectric multiferroics} },
  author={Spaldin, Nicola A and Ramesh, Rammamoorthy},
  journal={Nature Materials},
  volume={18},
  number={3},
  pages={203--212},
  year={2019},
  publisher={Nature Publishing Group UK London}
}

@article{pan2026long,
  url = {https://doi.org/10.1073/pnas.2530708123},
  title={ {Long-range magnetoelectricity in type-II multiferroic {NiI}$_2$} },
  author={Pan, Weiyi and Chen, Zefeng and Jiang, Tianxing and Wang, Haitao and Wu, Dezhao and Zhu, Weiqin and Xu, Zhiming and Li, Lianchuang and Feng, Junsheng and Zhang, Tong and Gu, Bing-Lin and Duan, Wenhui and Xu, Changsong},
  journal={Proceedings of the National Academy of Sciences},
  volume={123},
  number={30},
  pages={e2530708123},
  year={2026},
  publisher={National Academy of Sciences}
}

@article{4hzc-bm2f,
  url = {https://doi.org/10.1103/4hzc-bm2f},
  title = { {Microscopic Evidence of Spin-Driven Multiferroicity and Topological Spin Textures in Monolayer {NiI}$_{2}$} },
  author = {Wang, Haitao and Jiang, Tianxing and Pan, Weiyi and Wang, Xu and Wang, Hongyu and Tian, Junchao and Li, Lianchuang and Zhao, Dongming and Zhang, Qingle and Wang, Chenxi and Yang, Ying and Xiang, Hongjun and Xu, Changsong and Feng, Donglai and Zhang, Tong},
  journal = {Physical Review Letters},
  volume = {136},
  issue = {2},
  pages = {026402},
  numpages = {7},
  year = {2026},
  month = {Jan},
  publisher = {American Physical Society}
}

@article{amini2024atomic,
  url = {https://doi.org/10.1002/adma.202311342},
  title={ {Atomic-scale visualization of multiferroicity in monolayer {NiI}$_2$} },
  author={Amini, Mohammad and Fumega, Adolfo O and Gonz{\'a}lez-Herrero, H{\'e}ctor and Va{\v{n}}o, Viliam and Kezilebieke, Shawulienu and Lado, Jose L and Liljeroth, Peter},
  journal={Advanced Materials},
  volume={36},
  number={18},
  pages={2311342},
  year={2024},
  publisher={Wiley Online Library}
}

@article{fumega2022microscopic,
  url = {https://doi.org/10.1088/2053-1583/ac4e9d},
  title={ {Microscopic origin of multiferroic order in monolayer {NiI}$_2$} },
  author={Fumega, Adolfo O and Lado, JL},
  journal={2D Materials},
  volume={9},
  number={2},
  pages={025010},
  year={2022},
  publisher={IOP Publishing}
}

@article{PhysRevLett.131.036701,
  url = {https://doi.org/10.1103/PhysRevLett.131.036701},
  title = { {Realistic Spin Model for Multiferroic {NiI}$_{2}$} },
  author = {Li, Xuanyi and Xu, Changsong and Liu, Boyu and Li, Xueyang and Bellaiche, L. and Xiang, Hongjun},
  journal = {Physical Review Letters},
  volume = {131},
  issue = {3},
  pages = {036701},
  numpages = {6},
  year = {2023},
  month = {Jul},
  publisher = {American Physical Society}
}

@article{PhysRevB.109.144426,
  url = {https://doi.org/10.1103/PhysRevB.109.144426},
  title = { {Spin-dependent graph neural network potential for magnetic materials} },
  author = {Yu, Hongyu and Zhong, Yang and Hong, Liangliang and Xu, Changsong and Ren, Wei and Gong, Xingao and Xiang, Hongjun},
  journal = {Physical Review B},
  volume = {109},
  issue = {14},
  pages = {144426},
  numpages = {12},
  year = {2024},
  month = {Apr},
  publisher = {American Physical Society}
}

@article{PhysRevB.110.104427,
  url = {https://doi.org/10.1103/PhysRevB.110.104427},
  title = { {Physics-informed time-reversal equivariant neural network potential for magnetic materials} },
  author = {Yu, Hongyu and Liu, Boyu and Zhong, Yang and Hong, Liangliang and Ji, Junyi and Xu, Changsong and Gong, Xingao and Xiang, Hongjun},
  journal = {Physical Review B},
  volume = {110},
  issue = {10},
  pages = {104427},
  numpages = {8},
  year = {2024},
  month = {Sep},
  publisher = {American Physical Society}
}

@article{batzner20223,
  url = {https://doi.org/10.1038/s41467-022-29939-5},
  title={{E(3)}-equivariant graph neural networks for data-efficient and accurate interatomic potentials},
  author={Batzner, Simon and Musaelian, Albert and Sun, Lixin and Geiger, Mario and Mailoa, Jonathan P and Kornbluth, Mordechai and Molinari, Nicola and Smidt, Tess E and Kozinsky, Boris},
  journal={Nature Communications},
  volume={13},
  number={1},
  pages={2453},
  year={2022},
  publisher={Nature Publishing Group UK, London}
}

@article{musaelian2023learning,
  url = {https://doi.org/10.1038/s41467-023-36329-y},
  title={ {Learning local equivariant representations for large-scale atomistic dynamics} },
  author={Musaelian, Albert and Batzner, Simon and Johansson, Anders and Sun, Lixin and Owen, Cameron J and Kornbluth, Mordechai and Kozinsky, Boris},
  journal={Nature Communications},
  volume={14},
  number={1},
  pages={579},
  year={2023},
  publisher={Nature Publishing Group UK London}
}

@misc{geiger2022e3nn,
  url = {https://arxiv.org/abs/2207.09453},
  title={{e3nn}: {E}uclidean neural networks},
  author={Geiger, Mario and Smidt, Tess},
  note={arXiv:2207.09453},
  year={2022}
}

@article{yu2025prediction,
  url = {https://doi.org/10.1103/xlkt-4wk5},
  title={ {Prediction of room temperature ferroelectricity in subnano silicon thin films with an antiferroelectric ground state} },
  author={Yu, Hongyu and Deng, Shihan and Zhu, Haiyan and Xie, Muting and Zhang, Yuwen and Shi, Xizhi and Zhong, Jianxin and He, Chaoyu and Xiang, Hongjun},
  journal={Physical Review Letters},
  volume={135},
  number={15},
  pages={156801},
  year={2025},
  publisher={APS}
}

@misc{supp,
  note = {See Supplemental Material at [URL will be inserted by publisher] for the machine-learning potential, phonon and magnon spectra, zero-field states, molecular-dynamics protocol, and domain-fraction analysis.
    It presents static- and alternating-field simulations, polar-mode symmetry, the spin-lattice model, frozen-phonon calculations, the resonant response, and split-field domain-wall textures and charges.
    The Supplemental Material also contains Refs.~\cite{PhysRevB.54.11169,PhysRevB.47.558,PhysRevB.88.094407,togo2015first,toth2015linear,thompson2022lammps,Berg1981}.
  }
}

@article{tranchida2018massively,
  url = {https://doi.org/10.1016/j.jcp.2018.06.042},
  title={ {Massively parallel symplectic algorithm for coupled magnetic spin dynamics and molecular dynamics} },
  author={Tranchida, Julien and Plimpton, Steven J and Thibaudeau, Pascal and Thompson, Aidan P},
  journal={Journal of Computational Physics},
  volume={372},
  pages={406--425},
  year={2018},
  publisher={Elsevier}
}

@article{PhysRevLett.107.157202,
  url = {https://doi.org/10.1103/PhysRevLett.107.157202},
  title = { {General Theory for the Ferroelectric Polarization Induced by Spin-Spiral Order} },
  author = {Xiang, H. J. and Kan, E. J. and Zhang, Y. and Whangbo, M.-H. and Gong, X. G.},
  journal = {Physical Review Letters},
  volume = {107},
  issue = {15},
  pages = {157202},
  numpages = {5},
  year = {2011},
  month = {Oct},
  publisher = {American Physical Society}
}

@article{togo2015first,
  url = {https://doi.org/10.1016/j.scriptamat.2015.07.021},
  title={ {First principles phonon calculations in materials science} },
  author={Togo, Atsushi and Tanaka, Isao},
  journal={Scripta Materialia},
  volume={108},
  pages={1--5},
  year={2015}
}

@article{toth2015linear,
  url = {https://doi.org/10.1088/0953-8984/27/16/166002},
  title={ {Linear spin wave theory for single-{Q} incommensurate magnetic structures} },
  author={Toth, S. and Lake, B.},
  journal={Journal of Physics: Condensed Matter},
  volume={27},
  number={16},
  pages={166002},
  year={2015}
}

@article{thompson2022lammps,
  url = {https://doi.org/10.1016/j.cpc.2021.108171},
  title={{LAMMPS} -- a flexible simulation tool for particle-based materials modeling at the atomic, meso, and continuum scales},
  author={Thompson, Aidan P. and Aktulga, H. Metin and Berger, Richard and Bolintineanu, Dan S. and Brown, W. Michael and Crozier, Paul S. and in 't Veld, Pieter J. and Kohlmeyer, Axel and Moore, Stan G. and Nguyen, Trung Dac and Shan, Ray and Stevens, Mark J. and Tranchida, Julien and Trott, Christian and Plimpton, Steven J.},
  journal={Computer Physics Communications},
  volume={271},
  pages={108171},
  year={2022}
}

@article{PhysRevB.88.094407,
  url = {https://doi.org/10.1103/PhysRevB.88.094407},
  title = { {Dynamical structure factor of the triangular-lattice antiferromagnet} },
  author = {Mourigal, M. and Fuhrman, W. T. and Chernyshev, A. L. and Zhitomirsky, M. E.},
  journal = {Physical Review B},
  volume = {88},
  issue = {9},
  pages = {094407},
  numpages = {12},
  year = {2013},
  month = {Sep},
  publisher = {American Physical Society}
}

@article{Mochizuki2010,
  url = {https://doi.org/10.1103/physrevlett.105.147202},
  author = {Mochizuki, Masahito and Nagaosa, Naoto},
  title = {{Theoretically Predicted Picosecond Optical Switching of Spin Chirality in Multiferroics}},
  journal = {Physical Review Letters},
  volume = {105},
  pages = {147202},
  year = {2010}
}

@article{Bhattacharjee2014,
  url = {https://doi.org/10.1103/physrevlett.112.147601},
  author = {Bhattacharjee, Satadeep and Rahmedov, Dovran and Wang, Dawei and {\'I}{\~n}iguez, Jorge and Bellaiche, L.},
  title = {{Ultrafast Switching of the Electric Polarization and Magnetic Chirality in {BiFeO}$_3$ by an Electric Field}},
  journal = {Physical Review Letters},
  volume = {112},
  pages = {147601},
  year = {2014}
}

@article{Kubacka2014,
  url = {https://doi.org/10.1126/science.1242862},
  author = {Kubacka, T. and Johnson, J. A. and Hoffmann, M. C. and Vicario, C. and de Jong, S. and Beaud, P. and Gr{\"u}bel, S. and Huang, S.-W. and Huber, L. and Patthey, L. and Chuang, Y.-D. and Turner, J. J. and Dakovski, G. L. and Lee, W.-S. and Minitti, M. P. and Schlotter, W. and Moore, R. G. and Hauri, C. P. and Koohpayeh, S. M. and Scagnoli, V. and Ingold, G. and Johnson, S. L. and Staub, U.},
  title = {{Large-Amplitude Spin Dynamics Driven by a {THz} Pulse in Resonance with an Electromagnon}},
  journal = {Science},
  volume = {343},
  pages = {1333--1336},
  year = {2014}
}

@article{Forst2011,
  url = {https://doi.org/10.1038/nphys2055},
  author = {F{\"o}rst, M. and Manzoni, C. and Kaiser, S. and Tomioka, Y. and Tokura, Y. and Merlin, R. and Cavalleri, A.},
  title = {{Nonlinear phononics as an ultrafast route to lattice control}},
  journal = {Nature Physics},
  volume = {7},
  pages = {854--856},
  year = {2011}
}

@article{Nova2017,
  url = {https://doi.org/10.1038/nphys3925},
  author = {Nova, T. F. and Cartella, A. and Cantaluppi, A. and F{\"o}rst, M. and Bossini, D. and Mikhaylovskiy, R. V. and Kimel, A. V. and Merlin, R. and Cavalleri, A.},
  title = {{An effective magnetic field from optically driven phonons}},
  journal = {Nature Physics},
  volume = {13},
  pages = {132--136},
  year = {2017}
}

@article{Disa2020,
  url = {https://doi.org/10.1038/s41567-020-0936-3},
  author = {Disa, Ankit S. and Fechner, Michael and Nova, Tobia F. and Liu, Biaolong and F{\"o}rst, Michael and Prabhakaran, Dharmalingam and Radaelli, Paolo G. and Cavalleri, Andrea},
  title = {{Polarizing an antiferromagnet by optical engineering of the crystal field}},
  journal = {Nature Physics},
  volume = {16},
  pages = {937--941},
  year = {2020}
}

@article{Afanasiev2021,
  url = {https://doi.org/10.1038/s41563-021-00922-7},
  author = {Afanasiev, D. and Hortensius, J. R. and Ivanov, B. A. and Sasani, A. and Bousquet, E. and Blanter, Y. M. and Mikhaylovskiy, R. V. and Kimel, A. V. and Caviglia, A. D.},
  title = {{Ultrafast control of magnetic interactions via light-driven phonons}},
  journal = {Nature Materials},
  volume = {20},
  pages = {607--611},
  year = {2021}
}

@article{Stupakiewicz2021,
  url = {https://doi.org/10.1038/s41567-020-01124-9},
  author = {Stupakiewicz, A. and Davies, C. S. and Szerenos, K. and Afanasiev, D. and Rabinovich, K. S. and Boris, A. V. and Caviglia, A. and Kimel, A. V. and Kirilyuk, A.},
  title = {{Ultrafast phononic switching of magnetization}},
  journal = {Nature Physics},
  volume = {17},
  pages = {489--492},
  year = {2021}
}

@article{Song2022,
  url = {https://doi.org/10.1038/s41586-021-04337-x},
  author = {Song, Qian and Occhialini, Connor A. and Erge{\c{c}}en, Emre and Ilyas, Batyr and Amoroso, Danila and Barone, Paolo and Kapeghian, Jesse and Watanabe, Kenji and Taniguchi, Takashi and Botana, Antia S. and Picozzi, Silvia and Gedik, Nuh and Comin, Riccardo},
  title = {{Evidence for a single-layer van der Waals multiferroic}},
  journal = {Nature},
  volume = {602},
  pages = {601--605},
  year = {2022}
}

@article{Song2025,
  url = {https://doi.org/10.1038/s41586-025-09034-7},
  author = {Song, Qian and Stavri{\'c}, Srdjan and Barone, Paolo and Droghetti, Andrea and Antonenko, Daniil S. and Venderbos, J{\"o}rn W. F. and Occhialini, Connor A. and Ilyas, Batyr and Erge{\c{c}}en, Emre and Gedik, Nuh and Cheong, Sang-Wook and Fernandes, Rafael M. and Picozzi, Silvia and Comin, Riccardo},
  title = {{Electrical switching of a p-wave magnet}},
  journal = {Nature},
  volume = {642},
  pages = {64--70},
  year = {2025}
}

@article{Falletta2025,
  url = {https://doi.org/10.1038/s41467-025-59304-1},
  author = {Falletta, Stefano and Cepellotti, Andrea and Johansson, Anders and Tan, Chuin Wei and Descoteaux, Marc L. and Musaelian, Albert and Owen, Cameron J. and Kozinsky, Boris},
  title = {{Unified differentiable learning of electric response}},
  journal = {Nature Communications},
  volume = {16},
  pages = {4031},
  year = {2025}
}

@article{Maranzana2026,
  url = {https://doi.org/10.1038/s43246-026-01159-0},
  author = {Maranzana, Luca and Nagaosa, Naoto and Artyukhin, Sergey},
  title = {{Merons, hedgehogs and magnetoelectric switching in spiral multiferroics}},
  journal = {Communications Materials},
  volume = {7},
  pages = {266},
  year = {2026}
}

@article{Strungaru2024,
  url = {https://doi.org/10.1103/physrevb.109.224412},
  author = {Strungaru, Mara and Ellis, Matthew O. A. and Ruta, Sergiu and Evans, Richard F. L. and Chantrell, Roy W. and Chubykalo-Fesenko, Oksana},
  title = {{Route to minimally dissipative switching in magnets via terahertz phonon pumping}},
  journal = {Physical Review B},
  volume = {109},
  pages = {224412},
  year = {2024}
}

@article{Catalan2012,
  url = {https://doi.org/10.1103/revmodphys.84.119},
  author = {Catalan, G. and Seidel, J. and Ramesh, R. and Scott, J. F.},
  title = {{Domain wall nanoelectronics}},
  journal = {Reviews of Modern Physics},
  volume = {84},
  pages = {119--156},
  year = {2012}
}

@article{Meier2022,
  url = {https://doi.org/10.1038/s41578-021-00375-z},
  author = {Meier, Dennis and Selbach, Sverre M.},
  title = {{Ferroelectric domain walls for nanotechnology}},
  journal = {Nature Reviews Materials},
  volume = {7},
  pages = {157--173},
  year = {2022}
}

@article{Neubauer2009,
  url = {https://doi.org/10.1103/PhysRevLett.102.186602},
  title = {{Topological Hall Effect in the $A$ Phase of MnSi}},
  author = {Neubauer, A. and Pfleiderer, C. and Binz, B. and Rosch, A. and Ritz, R. and Niklowitz, P. G. and B{\"o}ni, P.},
  journal = {Physical Review Letters},
  volume = {102},
  pages = {186602},
  year = {2009}
}

@article{Nagaosa2013,
  url = {https://doi.org/10.1038/nnano.2013.243},
  title = {{Topological properties and dynamics of magnetic skyrmions}},
  author = {Nagaosa, Naoto and Tokura, Yoshinori},
  journal = {Nature Nanotechnology},
  volume = {8},
  pages = {899--911},
  year = {2013}
}

@article{Fert2017,
  url = {https://doi.org/10.1038/natrevmats.2017.31},
  title = {{Magnetic skyrmions: advances in physics and potential applications}},
  author = {Fert, Albert and Reyren, Nicolas and Cros, Vincent},
  journal = {Nature Reviews Materials},
  volume = {2},
  pages = {17031},
  year = {2017}
}

@article{PhysRevB.54.11169,
  url = {https://doi.org/10.1103/PhysRevB.54.11169},
  title = { {Efficient iterative schemes for ab initio total-energy calculations using a plane-wave basis set}},
  author = {Kresse, G. and Furthm\"uller, J.},
  journal = {Physical Review B},
  volume = {54},
  issue = {16},
  pages = {11169--11186},
  numpages = {0},
  year = {1996},
  month = {Oct},
  publisher = {American Physical Society}
}

@article{PhysRevB.47.558,
  url = {https://doi.org/10.1103/PhysRevB.47.558},
  title = { {Ab initio molecular dynamics for liquid metals}},
  author = {Kresse, G. and Hafner, J.},
  journal = {Physical Review B},
  volume = {47},
  issue = {1},
  pages = {558--561},
  numpages = {0},
  year = {1993},
  month = {Jan},
  publisher = {American Physical Society}
}

@article{Berg1981,
  url = {https://doi.org/10.1016/0550-3213(81)90568-X},
  title={ {Definition and statistical distributions of a topological number in the lattice {O}(3) $\sigma$-model} },
  author={Berg, B. and L{\"u}scher, M.},
  journal={Nuclear Physics B},
  volume={190},
  number={2},
  pages={412--424},
  year={1981}
}

@article{pnas_jiwei,
  url = {https://doi.org/10.1073/pnas.2422868122},
author = {Mao-Peng Miao  and Nanshu Liu  and Wen-Hao Zhang  and Jian-Wang Zhou  and Dao-Bo Wang  and Cong Wang  and Wei Ji  and Ying-Shuang Fu },
title = { {Spin-resolved imaging of atomic-scale helimagnetism in mono- and bilayer NiI$_2$} },
journal = {Proceedings of the National Academy of Sciences},
volume = {122},
number = {39},
pages = {e2422868122},
year = {2025}
}

@article{Johnson2015RuCl3,
  url = {https://doi.org/10.1103/PhysRevB.92.235119},
  author = {Johnson, R. D. and Williams, S. C. and Haghighirad, A. A. and Singleton, J. and Zapf, V. and Manuel, P. and Mazin, I. I. and Li, Y. and Jeschke, H. O. and Valent{\'\i}, R. and Coldea, R.},
  title = {{Monoclinic crystal structure of $\alpha$-RuCl$_3$ and the zigzag antiferromagnetic ground state}},
  journal = {Physical Review B},
  volume = {92},
  pages = {235119},
  year = {2015}
}

@article{Wildes2015NiPS3,
  url = {https://doi.org/10.1103/PhysRevB.92.224408},
  author = {Wildes, A. R. and Simonet, V. and Ressouche, E. and McIntyre, G. J. and Avdeev, M. and Suard, E. and Kimber, S. A. J. and Lan{\c{c}}on, D. and Pepe, G. and Moubaraki, B. and Hicks, T. J.},
  title = {{Magnetic structure of the quasi-two-dimensional antiferromagnet NiPS$_3$}},
  journal = {Physical Review B},
  volume = {92},
  pages = {224408},
  year = {2015}
}

@article{Zhang2021FePS3,
  url = {https://doi.org/10.1021/acs.nanolett.1c02188},
  author = {Zhang, Qi and Hwangbo, Kyle and Wang, Chong and Jiang, Qianni and Chu, Jiun-Haw and Wen, Haidan and Xiao, Di and Xu, Xiaodong},
  title = {{Observation of giant optical linear dichroism in a zigzag antiferromagnet FePS$_3$}},
  journal = {Nano Letters},
  volume = {21},
  pages = {6938--6945},
  year = {2021}
}

@misc{Cheng2026,
  author = {Cheng, Yang and Yu, Hongyu and Xu, Changsong and Xiang, Hongjun},
  title = {{Learning Spin-Dependent Polarization for Magnetoelectric Dynamics}},
  year = {2026},
  note = {arXiv:2612.18112},
  url = {https://arxiv.org/abs/2612.18112}
}

\end{document}